\documentclass[
   aps,           
   prd,           
   reprint,       
   groupedaddress,
   amsmath,       
   amssymb,       
   floatfix,      
]{revtex4-2}

\usepackage{graphicx}   
\usepackage{dcolumn}    
\usepackage{subfigure}
\usepackage{bm}         
\usepackage{amsmath}    
\usepackage{amssymb}    
\usepackage{color}      
\usepackage{xcolor}     
\usepackage[colorlinks=true, citecolor=blue, linkcolor=blue]{hyperref} 
\usepackage{orcidlink}

\newcommand{\be}{\begin{equation}}
\newcommand{\ee}{\end{equation}}

\selectfont
\allowdisplaybreaks[4]

\begin{document}


\title{Saturated-energy nonlinear electrodynamics and dynamically locked regular magnetic black holes}


\author{Wen-Hao Bian\,\orcidlink{0009-0005-9980-3376}}
\email{whbian@smail.nju.edu.cn}
\affiliation{School of Physics, Nanjing University, Nanjing, Jiangsu 210093, China}


\date{\today}

\begin{abstract}
In this work, by imposing four physical requirements of nonlinear electrodynamics (NED) in flat spacetime, we construct a single-coupling-parameter effective Lagrangian that encodes a physical field threshold, and thereby solve for the regular magnetic black hole. It has a de Sitter core, Reissner-Nordstr\"om (RN) asymptotics, and an ADM mass locked to the charge and the saturation scale. This locking follows from the Lagrangian rather than asymptotic matching and identifies the solution as a physically motivated one-dimensional curve within the Balart-Vagenas-type family at \(\alpha=8\), unlike the original BV case with free mass and charge. The black hole exists only above a sharp threshold, its horizons saturate to finite values, the weak and dominant energy conditions hold everywhere, the strong energy condition is violated only in the saturated core, and the effective light cone remains causal in the static exterior. We verify the validity of black-hole first law of thermodynamics at fixed saturation coupling, and find that the photon-sphere radius and black-hole shadow size grow with increasing dimensionless parameter $\lambda$, asymptotically approaching the RN limit. These results provide meaningful clues for related research on NED regular black holes
\end{abstract}


\maketitle


\section{Introduction}

Nonlinear electrodynamics (NED) extends Maxwell theory by making vacuum response and energy density functions of the electromagnetic field invariant~\cite{Plebanski1970book,Bronnikov2022arXiv,Luo2024arXiv}. When minimally coupled to general relativity NED provides a common matter source for regular black hole geometries free of central curvature singularities~\cite{Beato2000PLB,Bronnikov2001PRD,Balart2014PLB,Fan2016PRD}. Bardeen proposed the first static spherically symmetric regular black hole with an event horizon as a phenomenological metric that lacks an explicit matter Lagrangian~\cite{Bardeen1968}. Ay\'on‑Beato and Garc\'ia later interpreted the Bardeen spacetime as an exact self‑gravitating magnetic monopole within a specific NED framework~\cite{Beato2000PLB,Beato1999GRG}. Even so this reconstruction cannot select a fundamental Lagrangian on physical grounds~\cite{Beato2000PLB,Bokulic2024PLB,Mkrtchyan2022JHEP}. Furthermore standard reconstruction schemes yield electric‑sector descriptions that are multivalued or not globally analytic in \(F\). For this reason most existing studies adopt the purely magnetic sector~\cite{Burinskii2002PRD,Toshmatov2018PRD,Alencar2024EPJC,Alencar2026arXiv}. Although numerous regular NED black hole families have been reported it remains largely open which physical principle singles out a preferred Lagrangian from this infinite set.

A parallel line of research addresses electric‑magnetic duality~\cite{Gaillard1981NPB,Gibbons1995NPB,Bronnikov2018IJMPD}. Unlike Maxwell theory, generic NED does not support standard SO(2) duality rotations mapping purely electric to purely magnetic configurations within a single theory. One instead finds Field‑Polarization (FP) duality. It relates electric and magnetic spacetimes with identical metrics but different underlying NED Lagrangians~\cite{Bronnikov2001PRD,Bronnikov2018IJMPD,Bronnikov2000PRL}. Gibbons and Rasheed showed that gravity‑coupled NED admits such duality rotations only for a Lagrangian family governed by a single function of one variable. Born‑Infeld theory is a prominent example of this family~\cite{Gibbons1995NPB,Gibbons1996PLB,Rasheed2003arXiv}. Recent studies show SO(2) duality together with proper analyticity assumptions can select a unique SO(2)‑invariant NED Lagrangian consistent with a given spherically symmetric electrostatic solution~\cite{Mkrtchyan2022JHEP,Gibbons1995NPB,Bandos2020PRD}. These observations suggest duality plus analyticity can serve as a selection criterion for physically acceptable NED Lagrangians, rather than merely being an emergent symmetry of a pre‑defined theory.

Nevertheless, the Maxwell weak‑field limit and geometric regularity still admit infinitely many viable Lagrangians. Moreover, duality‑driven reconstructions separate electric and magnetic sectors and require extra analyticity assumptions that discard physically interesting theories. In addition, electric‑sector reconstructions often yield multivalued Lagrangians with real‑axis branch points, which hinder direct interpretation of physical threshold behaviour. For these reasons, this work follows an alternative route. Specifically, we do not adopt duality symmetry as an input. Instead, we enforce analyticity and physical‑threshold constraints directly on the vacuum‑response function. As a result, this yields a unique Lagrangian that consistently describes both electric and magnetic constitutive relations and is free of real‑axis branch points.

We impose four physical requirements valid in flat spacetime. These are (i) the Maxwell weak‑field limit, (ii) finite energy‑density saturation at large field strength, (iii) ghost‑free real analyticity over the full real field‑invariant axis, and (iv) one pair of complex‑conjugate zeros for the inverse‑squared secant‑response factor with no extra finite poles. The fourth condition draws on dispersion‑relation reasoning, where response‑function singularities signal physical excitation thresholds. Using the secant‑response factor, instead of the differential response, prevents integration from obscuring singularity structures. With a minimal even‑polynomial ansatz, these constraints uniquely determine the effective Lagrangian. When this NED is minimally coupled to general relativity for a purely‑magnetic monopole source, we derive a regular black‑hole spacetime with a de Sitter‑like core and Reissner‑Nordstr\"om asymptotics. Its ADM mass is dynamically locked to the magnetic charge and saturation scale. This mass‑charge relation originates from the Lagrangian itself, instead of asymptotic matching. Our constructed solution corresponds to \(\alpha=8\) within the wider Balart‑Vagenas‑type (BV) family of regular NED black holes, where mass and charge are free in the original BV setup but dynamically related here. We further show black‑hole configurations exist only above the critical dimensionless threshold $\lambda_{\rm ext}$. Both inner and outer horizons saturate at finite limiting radii. The weak and dominant energy conditions hold everywhere in spacetime, while the strong energy condition is violated only inside the saturated high‑density core. The effective light‑cone structure stays causal throughout the static exterior. We also confirm the black‑hole first law of thermodynamics holds at fixed saturation coupling $\beta$. The photon‑sphere and shadow radii grow with $\lambda$ and asymptotically approach the RN limit.

The remainder of this work is organized as follows. Sec.~\ref{Sec:II} constructs the effective Lagrangian of nonlinear electrodynamics. Sec.~\ref{Sec:III} solves the gravitational field equations and determines the mass function and metric function. Sec.~\ref{Sec:IV} discusses the fundamental properties of the black hole. We briefly summarize the conclusions in Sec.~\ref{Sec:V}.


\section{The effective Lagrangian in nonlinear electrodynamics}\label{Sec:II}

\subsection{ Field equations and vacuum response}

The full action for Einstein gravity minimally coupled to NED reads~\cite{Bronnikov2001PRD,Balart2014PLB,Bronnikov2018IJMPD,Toshmatov2019PRD,Dymnikova2019Uni,Uktamov2026EPJC}
\begin{eqnarray}
S=\frac{1}{16\pi}\int d^4x\sqrt{-g}\left[R - \mathcal{L}(F)\right],
\label{eq:fullaction}
\end{eqnarray}
where $R$ is the Ricci scalar, \(g=\det(g_{\mu\nu})\), and $F_{\mu\nu}=\partial_\mu A_\nu-\partial_\nu A_\mu$ is the electromagnetic field, which gives rise to the electromagnetic invariant 
\begin{eqnarray}
F=F_{\mu\nu}F^{\mu\nu}.\label{eq:F}
\end{eqnarray} 
$\mathcal{L}(F)$ is an arbitrary function leading
to the Maxwell theory at small $F$, $\mathcal{L}(F) \sim F$ as $F\to 0$. 

Varying the action with respect to the vector potential \(A_\mu\) yields the nonlinear electromagnetic field equations. Define
\begin{eqnarray}
\mathcal{L}_F=\frac{d\mathcal{L}}{dF}.
\end{eqnarray}
The inhomogeneous field equation reads~\cite{Bronnikov2001PRD,Dymnikova2019Uni,Lobo2007CQG}
\begin{eqnarray}
\nabla_\mu\left(\mathcal{L}_F F^{\mu\nu}\right)=0,\label{eq:Field_eq}
\end{eqnarray}
and obeys the Bianchi identities~\cite{Bronnikov2001PRD,Dymnikova2019Uni,Lobo2007CQG}
\begin{eqnarray}
\partial_{[\mu}F_{\nu\rho]}=0.
\end{eqnarray}
The field equation alone does not exhaust the information contained in $\mathcal{L}(F)$. The same Lagrangian also fixes how the vacuum responds to an applied field, and this response is governed not by 
$\mathcal{L}(F)$ itself but by its derivative $\mathcal{L}_F$. To see this, vary the matter action with respect to the potential. The excitation tensor is~\cite{Schellstede2016APB,Falciano2019PRD}
\begin{eqnarray}
\mathcal{H}^{\mu\nu}=\frac{\partial\mathcal{L}}{\partial F_{\mu\nu}},
\end{eqnarray}
equivalently,
\begin{eqnarray}
\mathcal{H}^{\mu\nu}\propto \mathcal{L}_F F^{\mu\nu},
\end{eqnarray}
so that the source-free equation $\nabla \mathcal{H}^{\mu\nu}=0$ is precisely Eq.~(\ref{eq:Field_eq}). The tensor $\mathcal{H}^{\mu\nu}$ is not an independent dynamical field; it is the constitutive tensor of the vacuum. In a $3+1$ split with
\begin{eqnarray}
F=2({\bm B}^2-{\bm E}^2),
\end{eqnarray}
one has $\partial F/\partial{\bm E}=-4{\bm E}$ and $\partial F/\partial{\bm B}=4{\bm B}$. Based on the matter Lagrangian density $\mathcal{L}_m=-\mathcal{L}/(16\pi)$ in Eq.~(\ref{eq:fullaction}), the standard constitutive fields are
\begin{eqnarray}
{\bm D}&=&\frac{\partial \mathcal{L}_m}{\partial {\bm E}}=\frac{\mathcal{L}_F}{4\pi}{\bm E},\\
{\bm H}&=&-\frac{\partial\mathcal{L}_m}{\partial {\bm B}}=\frac{\mathcal{L}_F}{4\pi}{\bm B}.
\end{eqnarray}
Thus the same factor $\mathcal{L}_F$ governs both electric and magnetic constitutive relations. It is convenient to absorb the $4\pi$ factor and define the geometric constitutive fields
\begin{eqnarray}
{\bm D}_g&\equiv& 4\pi{\bm D}=\mathcal{L}_F{\bm E},\\
{\bm H}_g&\equiv& 4\pi{\bm H}=\mathcal{L}_F{\bm B},
\end{eqnarray}
which are the standard constitutive structure of an isotropic medium with the relative vacuum response identification $\mathcal{L}_F\to \epsilon$ made explicit by Refs.~\cite{Novello2000PRD}.

Since the theory in flat spacetime must satisfy the weak field condition, $F \to 0$, and degenerates into Maxwell theory, $\mathcal{L} \to F$, one has $\lim_{F \to 0} \mathcal{L}/F=\mathcal{L}_F(0)=1$. It is therefore natural to normalize the response at zero field and define the differential response function
\begin{eqnarray}
\epsilon(F)\equiv \frac{\mathcal{L}_F(F)}{\mathcal{L}_F(0)}=\mathcal{L}_F(F).
\end{eqnarray}
Thus $\epsilon(F)=\mathcal{L}_F$ is not an independent dynamical postulate but a normalized definition with a field-theoretic origin. Therefore, under the Maxwell limit, it is satisfied that $\epsilon(0)=1$.

\subsection{Energy-momentum tensor and energy density}

We now perform the second variation of the same action, with respect to $g_{\mu\nu}$. While the variation with respect to $A_\mu$ determined the vacuum response and the excitation tensor, the metric variation determines the energy-momentum tensor, hence the energy density and the gravitational source. This gives the Einstein equation
\begin{eqnarray}
G_{\mu\nu}=R_{\mu\nu}-\frac12 g_{\mu\nu}R = 8\pi T_{\mu\nu},
\end{eqnarray}
in which the energy-momentum tensor sourced by the NED field is~\cite{Bronnikov2018IJMPD,Toshmatov2019PRD}
\begin{eqnarray}
T_{\mu\nu}=\frac{1}{4\pi}\left(\mathcal{L}_F F_{\mu\rho}F_\nu{}^\rho - \frac{1}{4}g_{\mu\nu}\mathcal{L}\right),
\end{eqnarray}
equivalently,
\begin{eqnarray}
T_{~\nu}^\mu=g^{\mu\alpha}T_{\alpha\nu}=\frac{1}{4\pi}\left(\mathcal{L}_F F_{~\rho}^\mu F_\nu{}^\rho - \frac{1}{4}\delta_\nu^\mu\mathcal{L}\right).
\end{eqnarray}
The energy density is defined as 
\begin{eqnarray}
\rho(F)=-T_{~t}^t=\frac{1}{4\pi}\left(\frac{1}{4}\mathcal{L}-\mathcal{L}_F F_{~\rho}^t F_t{}^\rho\right).
\end{eqnarray}
In a local orthonormal frame, with $F=2({\bm B}^2-{\bm E}^2)$, this becomes
\begin{eqnarray}
\rho(F)=\frac{1}{16\pi}\left[\mathcal{L}(F)+4\mathcal{L}_F(F)E^2\right].
\end{eqnarray}
For a static spherically symmetric configuration with electric and magnetic monopole components~\cite{Toshmatov2019PRD},
\begin{eqnarray}
F_{tr}=-\varphi'(r),\quad F_{\theta\phi}=P\sin\theta,
\end{eqnarray}
where $\varphi$ denotes electrostatic potential, and $P$ is the magnetic charge, one has
\begin{eqnarray}
F=2\left(\frac{P^2}{r^4}-F_{tr}^2\right),
\end{eqnarray}
and
\begin{eqnarray}
\rho(F)=\frac{1}{16\pi}\left[\mathcal{L}(F)+4\mathcal{L}_F(F)F_{tr}^2\right].
\end{eqnarray}
In the purely magnetic sector with $F_{t\alpha}=0$, we have $F_{t\rho}F_t^{~\rho}=0$, and therefore~\cite{Bronnikov2022arXiv}
\begin{eqnarray}
T_t^{~t}=-\frac{\mathcal{L}(F)}{16\pi},\quad \rho(F)=-T_t^{~t}=\frac{\mathcal{L}(F)}{16\pi}.
\end{eqnarray}
Thus the physical energy density is directly fixed by $\mathcal{L}(F)$ in the purely magnetic sector. This is the sector in which the regular black hole solutions will be constructed.

Furthermore, the theory requires the existence of a finite constant $\rho_c$ such that 
\begin{eqnarray}
\rho(F)\leq \rho_c,
\end{eqnarray}
for all $F$. In the purely magnetic sector, it is equivalent to $\mathcal{L}(F\to \infty)<\infty$. The bound is on the energy density, not on the field strength. A Maxwell-weak-field NED admits a globally regular static spherical solution if and only if the charge is purely magnetic and $\mathcal{L}$ is bounded at large $F$~\cite{Bronnikov2001PRD,Bronnikov2018IJMPD}.

On the other hand, $\mathcal{L}$ is real-analytic on the whole real $F$-axis, with
\begin{eqnarray}
\epsilon(F)=\mathcal{L}_F(F)>0,
\end{eqnarray}
and contains no fractional powers of $|F|$. Positivity of $\epsilon$ excludes ghosts. The exclusion of fractional powers ensures that the electric and magnetic sectors share the same analytic branch and removes the real-axis branch points present in several regular-NED sources~\cite{Nomura2020PRD,Kar2024EPJC,Felice2025PRD,Born1934PRSLA}.

\subsection{The effective Lagrangian}

The three preceding flat‑spacetime constraints, Maxwell weak‑field limit, saturated finite energy density at large \(|F|\), and ghost‑free real analyticity over the whole real‑$F$ axis, admit infinitely many NED candidates and cannot fix the Lagrangian uniquely.

We define the secant‑response factor
\begin{eqnarray}
\chi(F)
&=&
\frac{\rho(F)}{\rho
_{\rm Maxwell}(F)}
=
\frac{\mathcal{L}(F)}{F}\nonumber\\
&=&
\frac{1}{F}\int_0^F\epsilon(t)dt.\label{eq:define_chi}
\end{eqnarray}
Physically, \(\chi(F)\) compares the nonlinear Lagrangian density \(\mathcal{L}(F)\) against its Maxwell reference value $F$. It shows that \(\chi(F)\) is the running average of the differential response \(\varepsilon(t)\) from zero field up to field invariant $F$. It controls cumulative energy‑density quantities such as the vacuum self‑energy. From the Maxwell weak‑field axiom we immediately obtain the normalization 
\begin{eqnarray}
\chi(0)=1.\label{eq:chi0}
\end{eqnarray}
\begin{figure}
\centering
\includegraphics[width=3in]{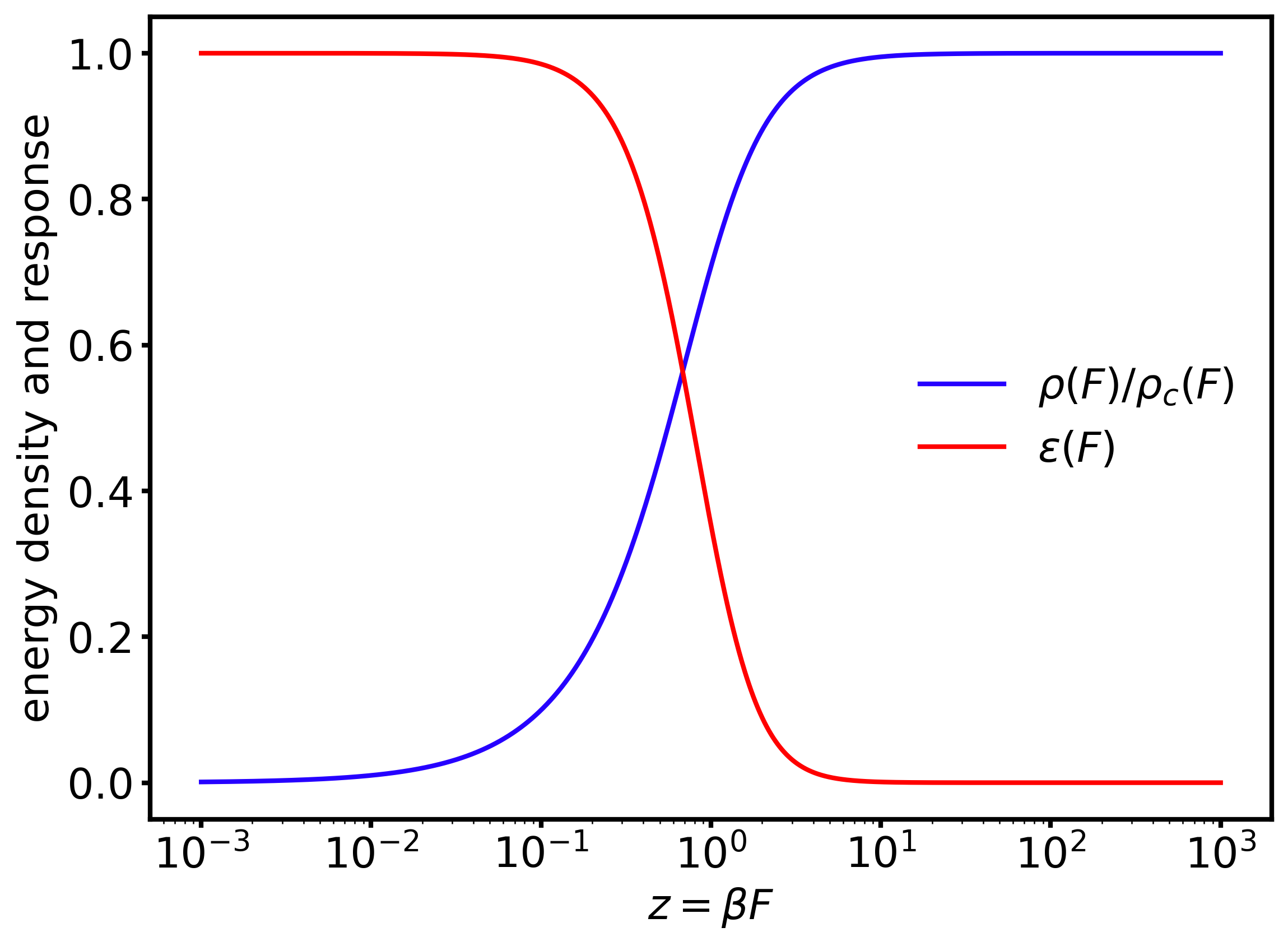}
\caption{Evolution of energy density $\rho(F)/\rho_c(F)$ and response function $\epsilon(F)$ with respect to $z = \beta F$.}
\label{fig:Fig1}
\end{figure}

Guided by dispersion‑relation arguments that connect singularities of response functions to physical excitation thresholds, we focus our constraint on \(\chi^{-2}\) rather than on \(\varepsilon\) or \(\chi\) directly. Direct constraints on the differential response \(\varepsilon\) are inconvenient, because integration modifies singularity structures. Integrals can turn poles of \(\varepsilon\) into branch cuts or branch points of \(\chi\), which obscures the direct counting of physical thresholds. Working with \(\chi^{-2}\) provides a cleaner mapping. Physical polarization thresholds manifest as complex zeros of \(\chi^{-2}\), while spurious intermediate resonances or extra field scales appear as finite poles of \(\chi^{-2}\). 

We impose a fourth working requirement. For 
\begin{eqnarray}
z\equiv \beta F,
\end{eqnarray}
with $\beta$ is a coupling with the dimension of length squared, \(\chi^{-2}(z)\) must be an entire function on the finite complex plane with only one conjugate pair of zeros and no extra finite poles. This encodes the hypothesis of a single vacuum‑polarization threshold, free of spurious intermediate resonances. Combined with the normalization condition (\ref{eq:chi0}), and under the additional minimal even-polynomial assumption, the lowest‑order entire function satisfying these requirements takes the form 
\begin{eqnarray}
\chi^{-2}(z)=1+z^{2}.
\end{eqnarray} 
Substituting back Eq.~(\ref{eq:define_chi}), we obtain the unique Lagrangian
\begin{eqnarray}
\mathcal{L}(F)=\frac{F}{\sqrt{1+(\beta F)^2}},\label{eq:L}
\end{eqnarray}
which gives rise to the energy density and differential response function
\begin{eqnarray}
\rho(F)
&=&
\frac{F}{16\pi\sqrt{1+(\beta F)^2}},\\
\epsilon(F)
&=&
\left[1+(\beta F)^2\right]^{-3/2}.
\end{eqnarray}
Its analytical structure provides a unique scale threshold of $F_c = 1/\beta$. Fig.~\ref{fig:Fig1} illustrates the evolution of energy density as the field strength increases, gradually reaching a saturation point from zero, with the saturation value being $\rho_c=F_c/(16\pi)$. Furthermore, the continuous variation of the response function was verified, and the boundary conditions satisfied $\epsilon(0) = 1$ and $\epsilon(\infty) = 0$.

\section{Static spherically symmetric ansatz and mass function}\label{Sec:III}

We now couple the flat‑space nonlinear electrodynamics derived in Sec.~\ref{Sec:II} to general relativity and solve the gravitational field equations.

\subsection{Purely magnetic truncation}

We restrict to the purely magnetic sector, $F_{t\alpha}=0$, with the monopole ansatz~\cite{Filyukov2018MPLA,Gera2021PRD,Bronnikov2024arXiv} 
\begin{eqnarray}
F_{\theta\phi}=P\sin\theta.
\end{eqnarray}
The electromagnetic invariant evaluates to
\begin{eqnarray}
F=F_{\mu\nu}F^{\mu\nu}=2P^{2}/r^{4}.
\end{eqnarray}
 With this ansatz the NED equation is solved before gravity is introduced. Indeed, 
\begin{eqnarray}
\sqrt{-g}\mathcal{L}_FF^{\theta\phi}=\mathcal{L}_F\frac{P}{r^2},\label{eq:eq17}
\end{eqnarray}
which depends on $r$ only. Therefore
\begin{eqnarray}
\nabla_\mu(\mathcal{L}_F F^{\mu\nu})=\frac{1}{\sqrt{-g}}\partial_\mu(\sqrt{-g}\mathcal{L}_F F^{\mu\nu})=0
\end{eqnarray}
holds identically. The only nonvanishing component is $(\mu,\nu)=(\theta,\phi)$. The right hand side vanishes because Eq.~(\ref{eq:eq17}) is independent of $\theta$ and $\phi$. The magnetic monopole is thus a consistent source for any $\mathcal{L}(F)$. The remaining problem is purely gravitational.

We adopt the static spherically symmetric metric ansatz
\begin{eqnarray}
ds^{2}=-f(r)dt^{2}+\frac{dr^{2}}{f(r)}+r^{2}\big(d\theta^{2}+\sin^{2}\theta\,d\phi^{2}\big),\label{eq:ds2}
\end{eqnarray}
where metric function
\begin{eqnarray}
f(r)=1-\frac{2\mu(r)}{r}.
\end{eqnarray} 
This ansatz is a symmetry choice made when solving the equations, not part of the theory. Since
\begin{eqnarray}
G_{t}^{~t}=-\frac{2\mu'(r)}{r^2},
\end{eqnarray}
Einstein’s equation $G_t^{~t}=8\pi T_t^{~t}$ gives
\begin{eqnarray}
-\frac{2\mu'(r)}{r^2}=-\frac{\mathcal{L}(F)}{2}\implies\mu'(r)=\frac{r^2}{4}\mathcal{L}(F).
\end{eqnarray}
We emphasize the logical status of this step. $\mu(r)$ is the unknown in an ordinary differential equation (ODE), not a prescribed shape factor. No mass parameter has been inserted into the theory. The mass function is an output of the field equations.
\begin{figure*}
\centering
\subfigure[]
{\includegraphics[width=2.3in]{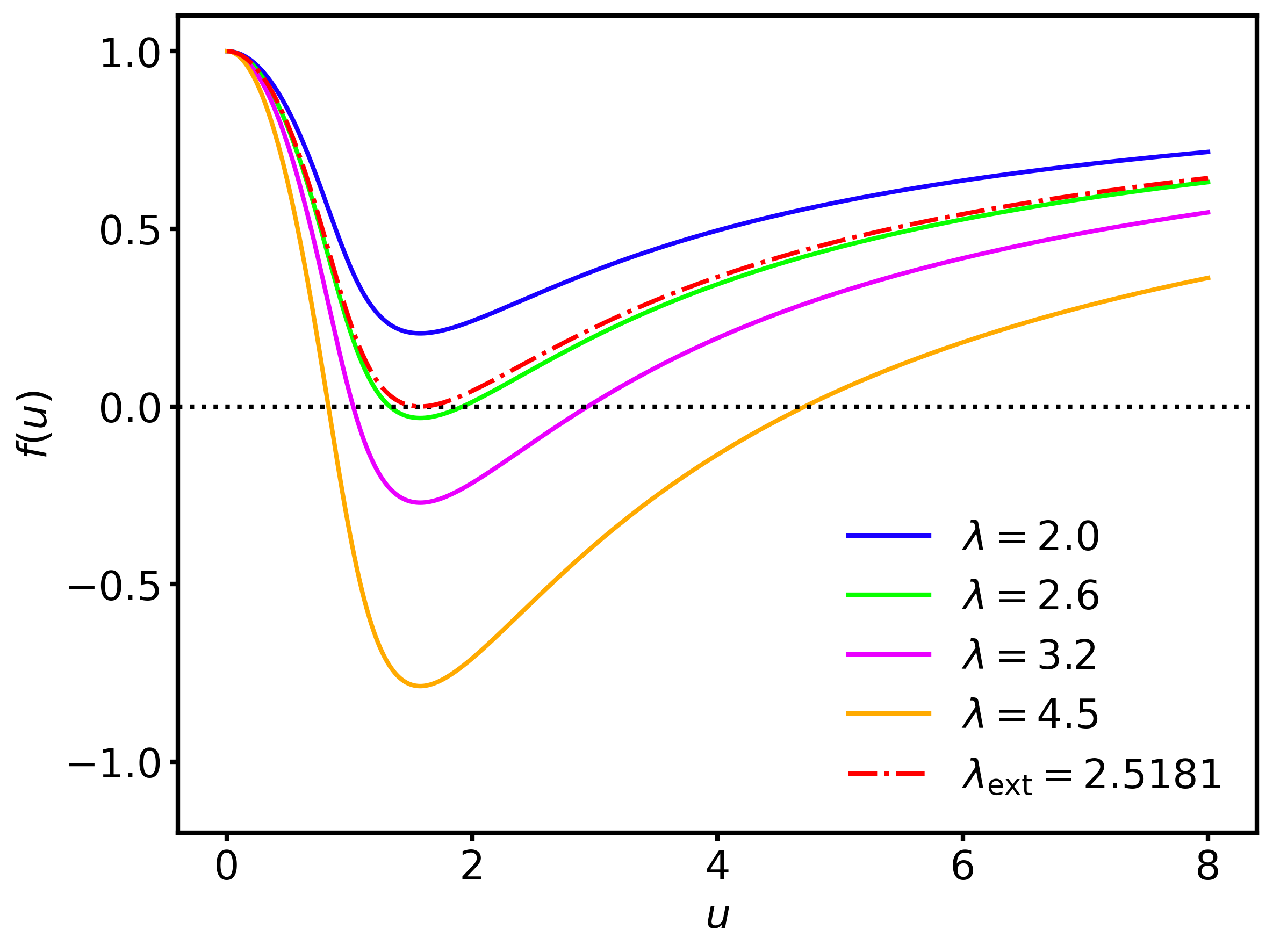}}
\subfigure[]
{\includegraphics[width=2.3in]{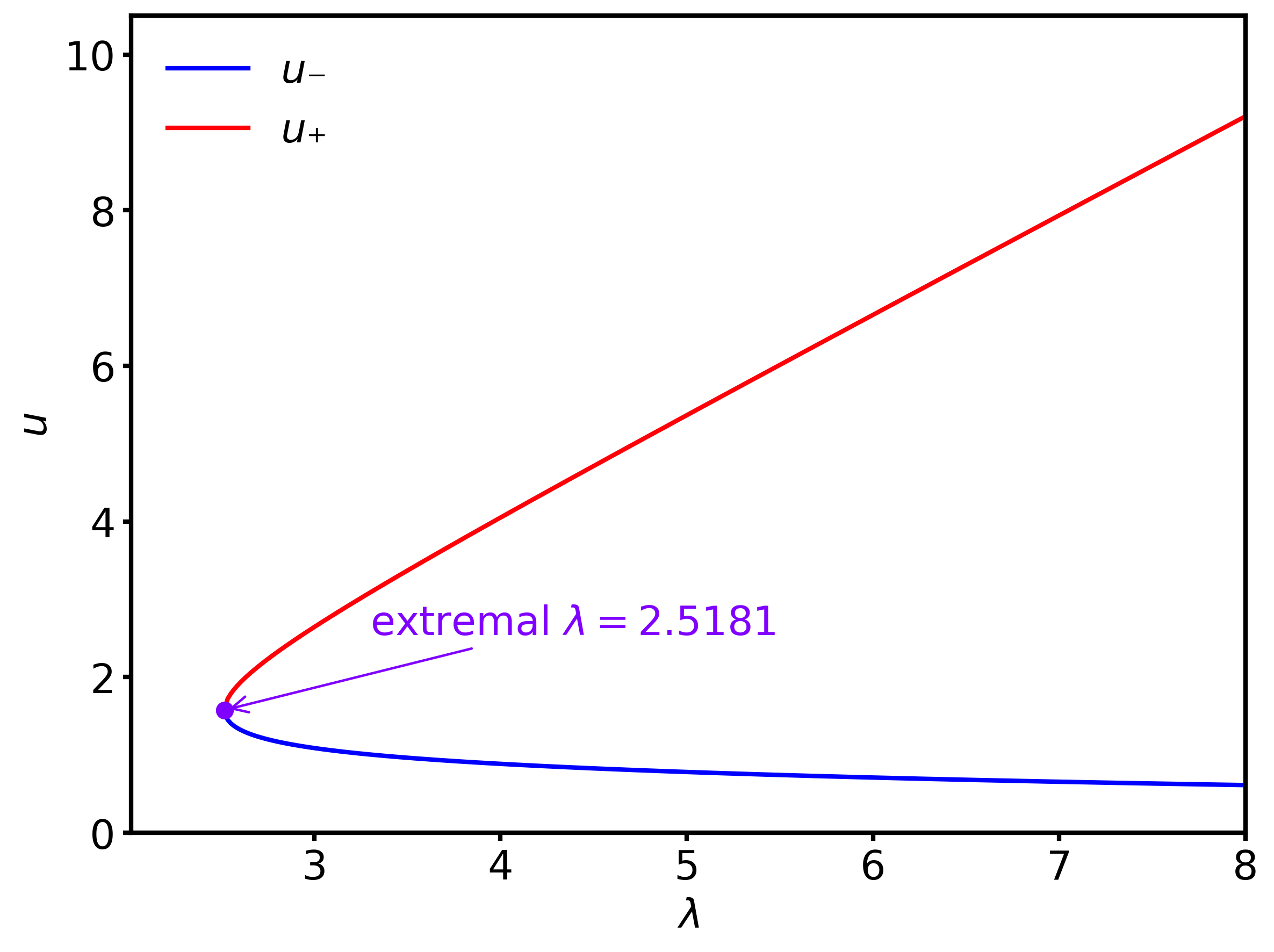}}
\subfigure[]
{\includegraphics[width=2.3in]{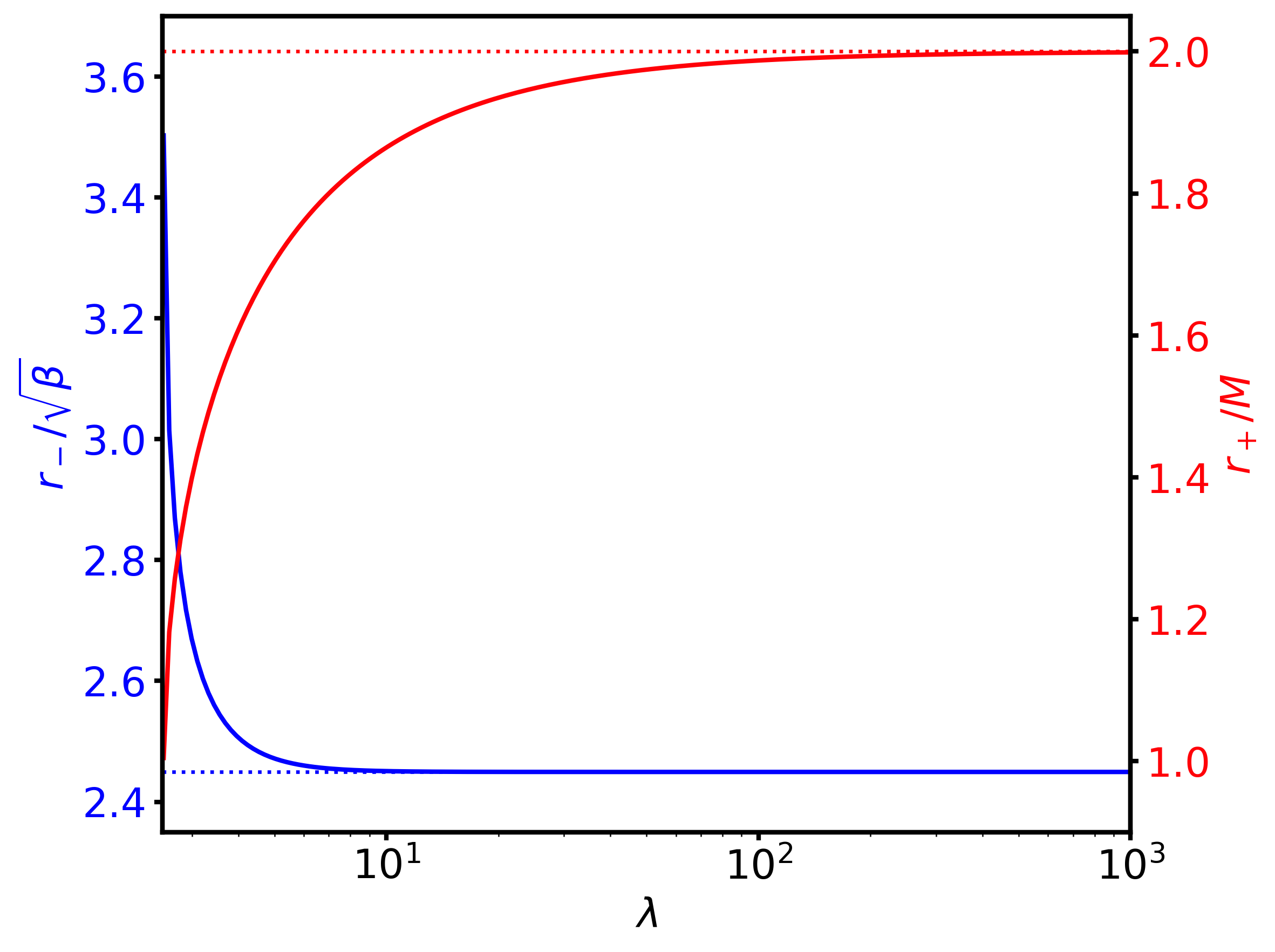}}
\caption{(a) Metric function for different values of $\lambda$. (b) Dimensionless horizon radii $u_\pm$ and (c) physical horizon radii $r_\pm$ as functions of $\lambda$.}
\label{fig:metric}
\end{figure*}

\subsection{Mass function and metric function}

The theory contains one dimensionful coupling $\beta$ and one solution label $P$. It is convenient to introduce the dimensionless combination
\begin{eqnarray}
\lambda\equiv \frac{P}{\sqrt{2\beta}},
\end{eqnarray}
and the dimensionless radial coordinate
\begin{eqnarray}
u\equiv \frac{r\sqrt{\lambda}}{P}.\label{eq:u_to_r}
\end{eqnarray}
In terms of these,
\begin{eqnarray}
\beta F &=& \frac{1}{u^4},\\
\mathcal{L}(F) &=& \frac{2\lambda^2}{P^2\sqrt{1+u^8}},\\
\mathcal{L}_F(F) &=& 
\frac{u^{12}}{(1+u^8)^{3/2}}.\label{eq:LF}
\end{eqnarray}
Only $\beta$ and $P$ are independent inputs. The parameter $\lambda$ is the single dimensionless parameter that controls the solution. By applying Eq.~(\ref{eq:u_to_r}), we can obtain 
\begin{eqnarray}
\frac{d\mu}{du}=\frac{P\sqrt{\lambda}}{2}\frac{u^2}{\sqrt{1+u^8}}.
\end{eqnarray}
Regularity at the origin requires $\mu(0)=0$. Otherwise $f(r)$ contains a term $-2C/r$ and the curvature diverges. With this boundary condition,
\begin{eqnarray}
\mu(u)=\frac{P\sqrt{\lambda}}{2}J(u),
\end{eqnarray}
with 
\begin{eqnarray}
J(u)=\int_0^u\frac{t^2dt}{\sqrt{1+t^8}}=\frac{u^3}{3}{}_2F_1\left(\frac{1}{2},\frac{3}{8};\frac{11}{8};-u^8\right).
\end{eqnarray}
Consequently, we obtain the regular metric function as
\begin{eqnarray}
f(u)=1-\lambda\frac{J(u)}{u},\label{eq:f_u}
\end{eqnarray}
where $u=r\sqrt{\lambda}/P$. It depends on the two independent inputs $P$ and $\beta$ only through the combination $\lambda=P/\sqrt{2\beta}$.

For small $r$ the geometry has a de Sitter core. As $u\to 0$, $J(u)\approx u^3/3$, then the metric degenerates into 
\begin{eqnarray}
f(r)\approx 1-\frac{\lambda}{3}u^2=1-\frac{1}{6\beta}r^2,
\end{eqnarray}
the geometry approaches de Sitter with an effective cosmological constant 
\begin{eqnarray}
\Lambda_{\rm eff}=\frac{1}{2\beta},\label{eq:Lambda}
\end{eqnarray}
fixed entirely by the saturation scale $F_c=1/\beta$. 

In the far-field region $u \to +\infty$, the mass function simplifies to
\begin{eqnarray}
M\equiv\mu(u)\big|_{u\to \infty}=\frac{P\sqrt{\lambda}}{2}J(\infty),
\end{eqnarray}
which is the ADM mass that is locked by the magnetic charge. In terms of $P$ and $\beta$,
\begin{eqnarray}
M=\frac{J(\infty)}{2^{5/4}}P^{3/2}\beta^{-1/4}.\label{eq:m_vs_q}
\end{eqnarray}
In other words, the ADM mass is determined by the magnetic charge $P$ and the coupling parameter $\beta$. This satisfies the general theorem that the mass and charge of a regular NED black hole cannot be independent of each other~\cite{Beato2000PLB,Bokulic2026PRD,Bokulic2024PLB}. On the other hand, the metric degenerates into the standard Reissner-Nordstr\"om (RN) black hole, 
\begin{eqnarray}
f(r)=1-\frac{2M}{r}+\frac{P^2}{r^2}.
\end{eqnarray}

It is worth emphasizing that this solution is precisely the \(\alpha=8\) case of BV black‑hole solutions~\cite{Balart2014PLB}. Their construction relies on asymptotic matching to the RN metric at infinity so that $M$ and $P$ remain free parameters. By contrast, the relation between $M$ and $P$ arises intrinsically from our Lagrangian (\ref{eq:L}). More precisely, subject to the constraint in Eq.~(\ref{eq:m_vs_q}), Eq.~(\ref{eq:f_u}) describes a one-dimensional curve inside the two‑dimensional \((M,P)\) parameter space of the \(\alpha=8\) BV family.

We examined the influence of different $\lambda$ values on $f(u)$ in the Fig.~\ref{fig:metric}(a). It reflects the existence of a minimum value
\begin{eqnarray}
\lambda_{\rm ext}=2.5181,
\end{eqnarray}
which ensures the existence of an event horizon for the black hole. When $\lambda < \lambda_{\rm ext}$, there is no event horizon; conversely, there are two horizons. As shown in Fig.~\ref{fig:metric}(b)-(c), as $\lambda$ increases, the inner horizon $u_-$ gradually decreases, and the limit satisfies
\begin{eqnarray}
u_-\approx\sqrt{\frac{3}{\lambda}}\left[1+\frac{243}{44\lambda^4}+\mathcal{O}(\lambda^{-5})\right],
\end{eqnarray}
which gives rise to the physical inner horizon satisfies the saturation value
\begin{eqnarray}
\frac{r_-}{\sqrt{\beta}}\to \sqrt{6}.
\end{eqnarray}
As for the outer horizon, its asymptotic behavior satisfies
\begin{eqnarray}
u_+\approx J(\infty)\lambda-\frac{1}{J(\infty)}-\frac{1}{J^3(\infty)\lambda}+\mathcal{O}(\lambda^{-2}),
\end{eqnarray}
by leveraging the mass-charge locking relationship Eq.~(\ref{eq:m_vs_q}), we obtain the physical outer horizon limit saturation value
\begin{eqnarray}
\frac{r_+}{M}\to 2,
\end{eqnarray}
which shown in Fig.~\ref{fig:metric}(c).

\section{Black-hole properties}\label{Sec:IV}

\subsection{Energy conditions}

In the purely magnetic sector, the stress tensor gives
\begin{eqnarray}
\rho&=&\frac{\rho_c}{\sqrt{1+u^8}},\\
p_{r}&=&-\rho,\\
p_{t}&=&\rho\frac{u^8-1}{u^8+1}.
\end{eqnarray}
the energy density $\rho$ is maximal at the center, $\rho(0)=\rho_c$, and decreases monotonically to zero as $u\to \infty$. The radial pressure is equal and opposite to $\rho$, while the tangential pressure changes sign at $u=1$, i.e. at the threshold radius 
\begin{eqnarray}
r_c=\frac{P}{\sqrt{\lambda}}.
\end{eqnarray}

The weak energy condition (WEC) and dominant energy condition (DEC) hold everywhere~\cite{Hawking1973book,Tipler1978PRD,Morris1988PRL,Li2023EPJC}
\begin{eqnarray}
\rho+p_r&=&0,\\
\rho-|p_t|&=&\rho\left(1-\frac{|u^8-1|}{u^8+1}\right)\geq 0.
\end{eqnarray}
The strong energy condition (SEC) is violated in the core~\cite{Hawking1973book}
\begin{eqnarray}\label{eq:SEC}
\rho+p_r+2p_t=2\rho\frac{u^8-1}{u^8+1}
\begin{cases}
>0,~~u>1,\\
=0,~~u=1,\\
<0,~~u<1.
\end{cases}
\end{eqnarray}
Thus the SEC holds in the Maxwellian region $r>r_c$ and is violated in the saturated core $r<r_c$, where $p_t<0$. This is the standard behavior of a de Sitter core~\cite{Dymnikova1992GRG,Shojai2022CQG,Sadeghi2026CQG}, the effective negative tangential pressure drives the accelerated expansion that replaces the singularity. The boundary of the violating region is exactly the threshold radius $r_c$, it is fixed by $F_c$ alone and does not depend on $M$ or on the horizon location. The SEC violation is therefore a direct, parameter-independent consequence of the saturation axiom, rather than a feature tuned by the mass.

\subsection{Effective light‑cone structure}\label{secIVB}

In $F$-dependent NED the background electromagnetic field modifies the propagation of its own perturbations. In the geometric-optics limit one linearizes the NED field equation around the background and obtains the Fresnel equation for the wave covector. For a purely magnetic background the Fresnel quartic factorizes, and the relevant polarization mode propagates on the effective metric~\cite{Toshmatov2019PRD,Plebanski1970book,Hehl2003book,Tlemissov2025PRD,Penafiel2026arXiv}
\begin{eqnarray}
ds_{\rm eff}^2=-\frac{1}{\mathcal{L}_F}\left[f(r)dt^2-\frac{dr^2}{f(r)}\right]+\frac{r^2}{\mathcal{C}}d\Omega^2,\label{eq:ds_eff}
\end{eqnarray}
where
\begin{eqnarray}
\mathcal{C}=\mathcal{L}_F+2F\mathcal{L}_{FF},\quad \mathcal{L}_{FF}=\frac{\partial^2\mathcal{L}_F}{\partial F^2}.
\end{eqnarray}
The factor $\mathcal{L}_F$ rescales the $t-r$ sector, while $\mathcal{C}$ rescales the angular sector and therefore controls the effective light cone. Since $\mathcal{L}_F>0$ in the ghost-free branch, the effective light cone is Lorentzian if and only if $\mathcal{C}>0$. The case $\mathcal{C}=0$ denotes optical degeneracy, where the angular part of Eq.~(\ref{eq:ds_eff}) diverges; $\mathcal{C}<0$ flips the sign of the angular sector and signals non-Lorentzian, non-causal propagation forbidden in exterior domains~\cite{Boillat1970JMP,Abalos2015arXiv}.

Based on the Lagrangian Eq.~(\ref{eq:L}), we obtain the dimensionless expression
\begin{eqnarray}
\mathcal{C}(u)=\frac{u^{12}\left(u^{8}-5\right)}{\left(1+u^{8}\right)^{5/2}}.
\end{eqnarray}
Hence
\begin{eqnarray}
C(u)>0\implies u>5^{1/8}\approx 1.2228.
\end{eqnarray}
The extremal horizon is located at $u_{\rm ext}=1.5766$, and all black-hole branches satisfy $u_+\geq u_{\rm ext}$. Since
\begin{eqnarray}
5^{1/8}<u_{\rm ext}\leq u_+,
\end{eqnarray}
one has $\mathcal{C}>0$ throughout the static exterior $u\geq u_+$. The degeneracy surface $\mathcal{C}=0$ lies strictly inside the outer horizon, so external observers see a causal effective light cone. In the weak-field limit $u\to \infty$, $\mathcal{L}_F\to 1$, $\mathcal{L}_{FF}\to 0$, and $\mathcal{C}\to 1$; Eq.~(\ref{eq:ds_eff}) then reduces to the background metric, recovering Maxwell propagation along null geodesics.

\subsection{The first law of black hole thermodynamics}

Thermodynamic quantities are evaluated at the outer Killing horizon \(u=u_{+}\) satisfying \(\lambda=u_{+}/J(u_{+})\). Hawking temperature from surface gravity \(\kappa=f'(r_{+})/2\) reads
\begin{eqnarray}
T_{h}=\frac{f'(r_{+})}{4\pi}=
\frac{1}{4\pi\sqrt{2\beta \lambda}\,u_{+}}
\left[1-\frac{u_{+}^{3}}{J(u_{+})\sqrt{1+u_{+}^{8}}}\right].
\end{eqnarray}
For black-hole branches $u_+\geq u_{\rm ext}$, the bracket is non-negative and vanishes at extremality, so $T_h\geq 0$. The entropy obeys the standard area law for Einstein gravity,
\begin{eqnarray}
S=\pi r_+^2=\pi\frac{P^2}{\lambda} u_+^2.
\end{eqnarray}
To write the first law we need the magnetic potential $\Phi_m$ conjugate to $P$. We do not impose the first-law identity as a definition of $\Phi_m$. Instead, we construct $\Phi_m$ directly from the Noether-charge framework for Einstein-NED thermodynamics. For the static spherically symmetric purely magnetic ansatz, the conjugate potential reduces to the radial integral~\cite{Li2023EPJC,Kruglov2024MPLA,Toshmatov2027PLB,Li2024PRD}
\begin{eqnarray}
\Phi_{m}=\int_{r_{+}}^{\infty}\frac{\mathcal{L}_{F}P}{r^{2}}dr,\label{eq:Phi_m}
\end{eqnarray}
in terms of $u$, 
\begin{eqnarray}
\Phi_m=\sqrt{\lambda}\int_{u_+}^\infty\frac{u^{10}}{(1+u^8)^{3/2}}du,
\end{eqnarray}
which is finite because the integrand falls as $u^{-2}$ at large $u$. In the Maxwell limit $\mathcal{L}_F=1$, Eq.~(\ref{eq:Phi_m}) reproduces $\Phi=P/r_+$. With $\beta$ fixed, the thermodynamic state space is one-parameter, labeled by $P$. The first law reads
\begin{eqnarray}
dM = T_{h}\,dS+\Phi_{m}\,dP.\label{eq:dM}
\end{eqnarray}
Here $M=M(P,\beta)$ is the ADM mass locked by the magnetic charge and the saturation scale; at fixed $\beta$, $dM$ arises solely from $dP$. The corresponding Smarr relation in this ensemble is
\begin{eqnarray}
M=2T_hS+\Phi_m P.\label{eq:Smarr}
\end{eqnarray}

In summary, the outer-horizon thermodynamics is well defined, $T_h$ and $S$ follow from the horizon geometry and the area law, $\Phi_m$ is finite and constructed from the Noether charge, and the fixed-$\beta$ first law (\ref{eq:dM}) is consistent with the Smarr relation (\ref{eq:Smarr}). The one-parameter first law is therefore governed solely by the magnetic charge $P$, with the saturation scale $\beta$ held fixed.

\begin{figure*}
\centering
\includegraphics[width=\linewidth]{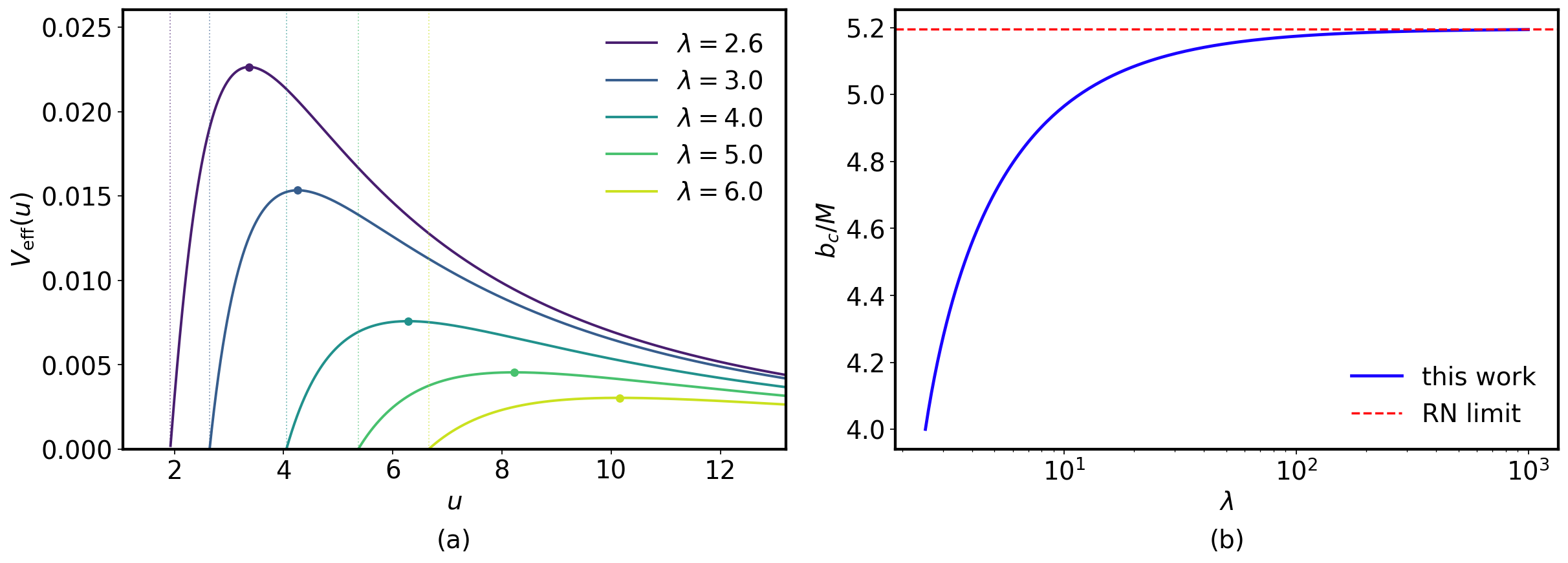}
\caption{Evolution of (a) effective potential with different $\lambda$, where dots mark the photon-sphere radii, and (b) shadow radius $b_{c}/M$.}
\label{fig:radius}
\end{figure*}
\subsection{Photon spheres and shadows}

The relevant photon sphere is not the null sphere of the background metric. For a purely magnetic background, one polarization branch is conformal to the background metric, while the nontrivial branch is governed by the effective metric and the birefringence factor \(\mathcal C\) derived in Sec.~\ref{secIVB}. Using the metric function \(f(u)\) and the exterior horizon \(u_+\), we apply the standard photon-sphere condition for a static spherically symmetric optical metric~\cite{Stuchlik2019EPJC,Toshmatov2026AoP,Ramadhan2026arXiv}.

For a static spherically symmetric optical metric written as
\begin{eqnarray}
ds_{\rm eff}^2=-A(r)\,dt^2+B(r)\,dr^2+R^2(r)\,d\Omega^2,
\end{eqnarray}
where $A=f/\mathcal{L}_F$, $B=1/(f\mathcal{L}_F)$, and $R^2=r^2/\mathcal{C}$. For a null geodesic of this metric, the conserved energy and angular momentum are
\begin{eqnarray}
E=A(r)\,\dot t,
\quad
L=R^2(r)\,\dot\phi
\quad(\theta=\pi/2).
\end{eqnarray}
The null condition \(g_{\mu\nu}\dot x^\mu\dot x^\nu=0\) then gives
\begin{eqnarray}
-A\dot t^2+B\dot r^2+R^2\dot\phi^2=0.
\end{eqnarray}
Substituting \(\dot t=E/A\) and \(\dot\phi=L/R^2\) yields
\begin{eqnarray}
\dot r^2
=E^2\mathcal L_F^2\left[1-b^2V_{\rm eff}(r)\right],
\quad
b\equiv\frac{L}{E},
\end{eqnarray}
with the effective potential
\begin{eqnarray}
V_{\rm eff}(r)\equiv\frac{A(r)}{R^2(r)}
=\frac{f(r)\,\mathcal C(r)}
{\mathcal L_F(r)\,r^2}.\label{eq:Veff1}
\end{eqnarray}
Its local maximum is the photon sphere. Indeed, circular null orbits satisfy
\begin{eqnarray}
V_{\rm eff}'(r_{\rm ps})=0,
\qquad
V_{\rm eff}''(r_{\rm ps})<0,\label{eq:Veffprime}
\end{eqnarray}
equivalently \((R^2/A)'|_{r_{\rm ps}}=0\). For a black-hole branch, \(V_{\rm eff}\to0\) at the horizon because \(f\to0\), and \(V_{\rm eff}\to0\) at infinity because \(V_{\rm eff}\sim r^{-2}\); a maximum exists in between, and it is the unstable photon sphere shown in the Fig.~\ref{fig:radius}(a).

In terms of the dimensionless variable \(u\), and using \(\mathcal C/\mathcal L_F=(u^8-5)/(1+u^8)\), $V_{\rm eff}$ becomes, up to a positive constant,
\begin{eqnarray}
V_{\rm eff}(u)\propto
\frac{f(u)\left(u^8-5\right)}
{u^2\left(1+u^8\right)}.\label{eq:Veff}
\end{eqnarray}
Fig.~\ref{fig:radius}(a) shows the evolution of the effective potential with the dimensionless coordinate $u$. The larger $\lambda$ is, the lower the effective potential becomes, and the larger the corresponding photon sphere radius. The largest exterior root \(u_{\rm ps}>u_+\) of the maximum condition fixes the physical photon-sphere radius
\begin{eqnarray}
r_{\rm ps}
=\frac{P}{\sqrt{\lambda}}\,u_{\rm ps}
=u_{\rm ps}\,P^{1/2}(2\beta)^{-1/4}.
\end{eqnarray}
The critical impact parameter follows from \(V_{\rm eff}(r_{\rm ps})=1/b_{c}^2\):
\begin{eqnarray}
b_{c}^2
=\frac{R^2(r_{\rm ps})}{A(r_{\rm ps})}
=\frac{P^2}{\lambda}\,
\frac{u_{\rm ps}^2(1+u_{\rm ps}^8)}
{(u_{\rm ps}^8-5)\,f(u_{\rm ps})}.
\end{eqnarray}
For a static observer at \(r_o>r_{\rm ps}\), the shadow angular radius is
\begin{eqnarray}
\sin^2\alpha_{\rm sh}
=b_{c}^2\,\frac{A(r_o)}{R^2(r_o)}
=b_{c}^2\,
\frac{f(r_o)\,\mathcal C(r_o)}
{r_o^2\,\mathcal L_F(r_o)}.
\end{eqnarray}
At infinity, \(A(r_o)\to1\), \(R^2(r_o)\to r_o^2\), and the shadow radius is \(b_{c}\).

Since all black-hole branches satisfy \(u_+\ge u_{\rm ext}=1.5766>5^{1/8}\), the denominator in Eq.~(\ref{eq:Veff}) is positive throughout the exterior, so the maximum of \(V_{\rm eff}\) and the photon sphere are well defined for external observers. In the Maxwell limit \(\mathcal L_F\to1\), \(\mathcal C\to1\), Eq.~(\ref{eq:Veff1}) reduces to \(V_{\rm eff}=f/r^2\), and Eq.~(\ref{eq:Veffprime}) reduces to \(2f-rf'=0\). As shown in Fig.~\ref{fig:radius}(b), near extremality the shadow is about \(22\%\) smaller than that of a RN black hole of the same mass, \(b_{c}\simeq0.78\,b_{c}^{\rm RN}\). As $\lambda$ increases, the shadow $b_{c}$ gradually increases and eventually asymptotically approaches the behavior of a RN black hole.

\section{Summary}\label{Sec:V}

In this work, we derive a saturated-energy nonlinear electrodynamics from the vacuum response and energy density. The Maxwell weak-field limit, finite energy-density saturation, ghost-free real analyticity, and a single vacuum-polarization threshold encoded in the secant response select the effective Lagrangian in Eq.~(\ref{eq:L}).

Coupling this theory to gravity with a purely magnetic monopole yields the regular black hole of Eq.~(\ref{eq:f_u}). The solution has a de Sitter core with the effective cosmological constant in Eq.~(\ref{eq:Lambda}), approaches the Reissner-Nordstr\"om metric at infinity, and has its ADM mass locked to the charge as well as saturation scale through Eq.~(\ref{eq:m_vs_q}). This mass-charge relation follows from the Lagrangian rather than from asymptotic matching, and it identifies the solution as a physically interpreted one-dimensional curve within the Balart-Vagenas-type (BV) family at \(\alpha=8\), in contrast to BV where $M$ and $P$ are independent free parameters.

The horizon analysis shows that black holes exist only above the extremal dimensionless threshold $\lambda_{\rm ext}$, and inner/outer horizons saturate to finite values. The weak and dominant energy conditions hold everywhere, while the strong energy condition (SEC) is violated only in the saturated core. The threshold condition for SEC violation is fixed solely by the saturation scale of the theory in Eq.~(\ref{eq:SEC}) and the accompanying discussion, whereas the corresponding physical radial position further depends on the magnetic charge and $\lambda$. In addition, the effective light cone remains Lorentzian and causal throughout the static exterior, since the degeneracy surface lies inside the outer horizon. In the weak-field limit the effective metric reduces to the background metric and Maxwell propagation is recovered. Finally, the results show that the photon sphere radius of the black hole gradually increases as $\lambda$ increases, and the black hole shadow also increases accordingly, approaching the RN limit.

The analytic response structure alone fixes the Lagrangian and thereby predicts the core scale, the mass-charge relation, the energy-condition boundary, and the exterior causal structure without additional tuning. The construction also gives a physical NED interpretation to a previously special BV regular black hole solution at $\alpha=8$. We hope that these results provide some valuable clues for research related to NED regular black holes.


\section*{Acknowledge}
The author gratefully acknowledges support received throughout this research. Full scientific responsibility for this work lies with the author. Limited \emph{AI} assistance is used solely for language polishing of the manuscript.


\end{document}